\documentclass[11pt]{article}
\usepackage[margin=0.93in]{geometry}
\usepackage[T1]{fontenc}
\usepackage{lmodern,microtype}
\usepackage{amsmath,amssymb,amsthm,mathtools,booktabs,array,enumitem,tabularx,graphicx,placeins}
\usepackage[hidelinks]{hyperref}
\setlist{nosep,leftmargin=*}
\newcommand{\F}{\mathbb F}
\newcommand{\Z}{\mathbb Z}
\newcommand{\wt}{\operatorname{wt}}

\newcommand{\rank}{\operatorname{rank}}
\newcommand{\Ker}{\operatorname{ker}}
\newcommand{\gcdp}{\operatorname{gcd}}

\newtheorem{proposition}{Proposition}[section]
\newtheorem{example}[proposition]{Example}
\theoremstyle{remark}
\newtheorem*{designremark}{Remark}
\title{Algebraic Methods for Constructing Sparse Quantum CSS Codes:\\Polynomial Supports, Prescribed Roots, and Covers}
\author{Roxana~Smarandache, Vahid~Nourozi, and David~G.~M.~Mitchell}
\date{}
\begin{document}
\maketitle
\begin{abstract}
We develop algebraically guided methods for constructing sparse binary quantum CSS codes, motivated by the challenge of retaining the dimensional control of cyclic codes while obtaining low-weight parity checks and useful logical distances. The factors of $x^N+1$ determine cyclic kernels, but neither sparse check representations nor quantum distance follow from their selection alone. We present three complementary construction routes: root-controlled lifted-product and generalized bicycle checks, permutation-block lifts, and sparse parity-check polynomials for prescribed cyclic ideals. In the determinant-guided family, we obtain exact $[[882,24,32]]$, a certified distance improvement over the $[[882,24,24]]$ B1 code at the same length and dimension; exact $[[1134,24,32]]$; and $[[2550,32,d_Q]]$ with $32\le d_Q\le56$. At length $1270$, a determinant-guided modification of the published B3 code also gives $[[1270,28,d_Q]]$ with $30\le d_Q\le64$, illustrating that the approach remains competitive in another polynomial-block architecture. At length $126$, two-circulant root-controlled constructions give exact $[[126,28,10]]$, $[[126,28,11]]$, and $[[126,28,12]]$ codes, compared with the published A2 code $[[126,28,8]]$. All three have check-row weight $11$ instead of $10$; their Tanner four-cycle counts are $189$, $315$, and $441$, respectively, and the last attains the restricted optimum in a computer-assisted classification of the five-plus-six-term family. A B2-derived construction gives exact $[[882,48,24]]$ at unchanged row weight eight and with no four-cycles, while an A1-derived code has exact $[[254,28,24]]$ at unchanged row weight ten. The length-$2550$ example links determinant factors and constituent cyclic codes to quotient-code distance screening and mixed-component logical operators. For hypergraph-product constructions, a permutation-block lift of a sparse cyclic constituent gives $[[14112,338,30]]$. We also exhibit distinct sparse parity-check representations of the same cyclic code with different Tanner graphs; for example, a length-$63$ constituent yields $[[7938,242,26]]$ with a four-cycle-free representation. An explicit short-logical counterexample motivates a preliminary screen based on sparse polynomial relations and minimum-weight completions. We distinguish exact distances, computer-assisted lower bounds, and explicit upper-bound witnesses throughout, and emphasize reproducible design choices rather than an unrestricted parameter search.
\end{abstract}

\section{Introduction}\label{sec:intro}
\subsection{From cyclic codes to sparse quantum constructions}
The investigation underlying this paper began with a familiar but difficult question: can one use the algebraic control afforded by cyclic codes to construct useful quantum error-correcting codes?  A cyclic code can be described through factors of $x^N+1$; the choice of factors determines its dimension and constrains its classical distance.  This makes cyclic codes an attractive source of constituents for CSS constructions.  The difficulty is that a good algebraic code does not automatically come with a low-weight parity-check matrix.  A dense check representation may defeat the purpose of constructing an LDPC quantum code, even when its dimension and distance are promising.

A first conceptual change was to consider generalized bicycle (GB) checks, in the tradition of sparse quantum constructions from circulant blocks~\cite{MacKayMitchisonMcFadden2004,BravyiEtAl2024}.  Two cyclic polynomial components can be assembled into commuting circulant blocks, so that CSS orthogonality is automatic.  The construction retains the arithmetic of $\F_2[x]/(x^N+1)$ while allowing us to choose two sparse supports rather than only a single cyclic polynomial.  The cyclic factor structure continues to govern the rank.  Yet the added freedom does not by itself resolve the distance problem: short logical operators can persist even in sparse, four-cycle-free matrices.

This led to a second use of cyclic algebra.  Instead of requiring the quantum check itself to arise from two circulants, one can use cyclic polynomials as parity-check polynomials of the \emph{classical constituent codes} in a hypergraph product (HGP), or in quasi-cyclic lifted-product (LP) constructions, introduced by Panteleev and Kalachev as generalized hypergraph-product (GHP) codes~\cite{PanteleevKalachev2021,PanteleevKalachev2022}.  The constituent kernels may be controlled by prescribed factors, while their check representations can be designed for low weight and good Tanner-graph structure.  This separates two design questions that had initially been entangled: \emph{which code or kernel do we want?} and \emph{which sparse matrix should represent it?}

Once that separation is made, several further moves become available.  We can change monomials to binomials while preserving selected roots; replace one cyclic check by another having exactly the same kernel; or replace scalar polynomial taps with permutation blocks to form covers.  These operations do not all preserve the same invariant.  Some preserve a prescribed dimension, some preserve an entire classical kernel, and others deliberately change a kernel while improving the graph.  The mathematical task is to identify precisely what each operation controls, and to verify what it does \emph{not} control.

The constructions of Panteleev and Kalachev~\cite{PanteleevKalachev2021}, including their A1, A2, B1, B2, B3, and C1 examples, provide useful points of comparison. Our emphasis is on the algebraic choices available to the designer: controlling common roots in commuting polynomial blocks, introducing permutation-block lifts of classical constituents, and changing sparse parity-check representations while preserving a cyclic code. These operations control different invariants and need not be equivalent. Our objective is not to catalog all known quantum codes but to make the choices, their motivations, and the necessary failure tests accessible to other constructors.

\paragraph{Organization of the paper.}
The rest of the paper is organized by the two CSS architectures and the choices made within them. Section~\ref{subsec:overview} first compares representative constructions, and Section~\ref{subsec:notation} fixes the cyclic notation and recalls the two check-matrix forms. Section~\ref{sec:ghp} develops root-controlled LP constructions: we begin with the common-root observation in the B1 code, then use determinant-guided and direct root-prescription methods to obtain sparse matrices with certified distance bounds. Section~\ref{sec:hp} turns to ordinary hypergraph-product (HGP) codes, first constructing new sparse classical constituents through permutation-block lifts and then finding alternative sparse checks for a fixed cyclic ideal. Section~\ref{sec:conclusion} summarizes what each algebraic choice controls and the additional checks needed to establish quantum distance.

\paragraph{The recurring principle.}
A factor of $x^N+1$ is an algebraic handle on rank, kernel structure, and potentially classical distance; it is \emph{not} a certificate of sparse checks, favorable Tanner cycles, or large quantum logical distance.  The examples below illustrate how to use the factor information first and then impose the additional properties that the quantum construction requires.

\subsection{Overview of constructions and contributions}\label{subsec:overview}
Table~\ref{tab:front} provides a compact guide to representative constructions developed in this paper. It gives the quantum parameters, quantum-check row weights, and a defining polynomial, with a pointer to the full matrix or permutation assignment. For the LP and GB codes, $b(x)$ must be used together with the indicated polynomial matrix $A$; for the fixed-ideal HGP codes, $h(x)$ specifies the cyclic constituent; and for permutation-block lifts, $h(x)$ lists only the starting cyclic terms, with the permutation assignments specified later. The table is not intended as a performance ranking across different lengths and check densities. Exact distances and certified intervals are distinguished throughout.
\begin{table}[htbp]
\centering\scriptsize
\setlength{\tabcolsep}{3.5pt}
\renewcommand{\arraystretch}{1.18}
\caption{Representative constructions and where to find their complete definitions. In LP and GB rows the displayed polynomial is $b(x)$, with $A$ specified at the indicated location. In fixed-ideal HGP rows, $h(x)$ is the parity-check polynomial of the cyclic constituent; in lift rows it identifies the starting taps only. An integer distance is exact; intervals combine certified lower bounds with known upper bounds. Row weights refer to the quantum checks.}
\label{tab:front}
\begin{tabularx}{\textwidth}{@{}p{2.32cm}p{3.36cm}c p{4.07cm}X@{}}\toprule
Method & Quantum parameters & $w_{\rm row}$ & Defining polynomial & Full construction\\\midrule
LP: roots & $[[126,12,12]]$ & 7 & $b=1+x+x^3$ & Sec.~\ref{subsec:Bother}, Table~\ref{tab:Bbasic}\\
GB: two-circ. & $[[126,28,10]]$ & 11 & \shortstack[l]{$b=1+x^2+x^{11}$\\$+x^{15}+x^{43}+x^{49}$} & Example~\ref{ex:A2-improvement}\\
GB: two-circ. & $[[126,28,11]]$ & 11 & $b=1+x+x^{13}+x^{33}+x^{52}+x^{61}$ & Example~\ref{ex:A2-middle}\\
GB: two-circ. & $[[126,28,12]]$ & 11 & \shortstack[l]{$b=1+x+x^{18}+x^{19}$\\$+x^{44}+x^{50}$} & Example~\ref{ex:A2-optimum}\\
LP: roots & $[[150,16,8]]$ & 8 & $b=1+x+x^4$ & Sec.~\ref{subsec:determinant-screen}, Table~\ref{tab:Bdet}\\
LP: roots & $[[270,16,22]]$ & 8 & $b=1+x+x^4$ & Sec.~\ref{subsec:Bother}, Table~\ref{tab:Bbasic}\\
GB: two-circ. & $[[254,28,24]]$ & 10 & $b=1+x^{21}+x^{25}+x^{94}+x^{100}$ & Sec.~\ref{subsec:Bother}, Table~\ref{tab:PK-comparison}\\
LP: roots & $[[882,24,32]]$ & 7 & $b=1+x+x^6$ & $A_7$, Sec.~\ref{subsec:determinant-screen}\\
LP: roots & $[[882,48,24]]$ & 8 & $b=1+x+x^6$ & Sec.~\ref{subsec:Bother}, Table~\ref{tab:PK-comparison}\\
LP: roots & $[[1134,24,32]]$ & 8 & $b=1+x+x^6$ & $A_9$, Sec.~\ref{subsec:determinant-screen}\\
LP: roots & $[[1270,28,30\le d_Q\le64]]$ & 7 & $b=1+x+x^7$ & $A_{\mathrm{B3}}^{\mathrm{mod}}$, Sec.~\ref{subsec:determinant-screen}\\
LP: roots & $[[2550,32,32\le d_Q\le56]]$ & 8 & $b=1+x^{10}+x^{21}$ & Sec.~\ref{subsec:determinant-screen}\\
HGP: fixed ideal & $[[4050,72,18]]$ & 10 & $h=1+x+x^3+x^{12}+x^{17}$ & Sec.~\ref{sec:fixed}, Table~\ref{tab:Ccatalog}\\
HGP: fixed ideal & $[[7938,242,26]]$ & 10 & $h=1+x+x^5+x^{28}+x^{49}$ & Sec.~\ref{sec:fixed}, Table~\ref{tab:Ccatalog}\\
HGP: perm. lift & $[[14112,338,30]]$ & 6 & $h=1+x+x^5$ (taps) & Sec.~\ref{sec:hplifts}, Table~\ref{tab:Acatalog}\\
HGP: affine/Singer & $[[4700178,9248,420]]$ & 6 & $h=1+x+x^5$ (taps) & Sec.~\ref{sec:hplifts}, Table~\ref{tab:Acatalog}\\\bottomrule
\end{tabularx}
\end{table}
\FloatBarrier
The very large affine/Singer example illustrates algebraic certification at scale; it is not presented as a practical-length recommendation. The following sections supply the defining matrices, the design choices, and the evidence behind the reported parameters.

\subsection{Notation and two CSS architectures}\label{subsec:notation}
Before turning to the recipes, we fix the small amount of notation they share.  For odd $L$, let $R_L=\F_2[x]/(x^L+1)$.  Multiplication by $a(x)\in R_L$ represents a binary circulant $H_a$, and its transpose corresponds to multiplication by $a(x^{-1})$.  Thus a polynomial can describe a large binary matrix without requiring us to write the matrix explicitly.  More importantly, its common factors with $x^L+1$ tell us the dimension of its kernel.  With $g=\gcdp(h,x^L+1)$, we have
\begin{equation}\label{eq:gcd}
\dim\Ker H_h=\deg g,\qquad \Ker H_h=\langle (x^L+1)/g\rangle.
\end{equation}
This distinction will recur throughout the paper: requiring a chosen factor $g_0$ to divide $h$ guarantees some desired roots, but may leave additional roots.  To obtain exactly the intended cyclic kernel we need $\gcdp(h,x^L+1)=g_0$.

To turn these classical ingredients into quantum codes, we use the CSS construction~\cite{CalderbankShor1996,Steane1996} with binary checks satisfying $H_XH_Z^T=0$; their quantum dimension is $k=n-\rank H_X-\rank H_Z$.  Two architectures appear repeatedly below.  They share the same cyclic tools, but they assemble the constituent matrices differently:
\begin{align}
\text{commuting blocks:}\quad&H_X=[A\ B],&H_Z=[B^T\ A^T], \quad AB=BA,\label{eq:bb}\\
\text{square hypergraph product (HGP):}\quad&H_X=[H\otimes I\ \ I\otimes H^T],&H_Z=[I\otimes H\ \ H^T\otimes I].\label{eq:hgp}
\end{align}
The architectures serve different roles in our construction program. In the LP approach of Section~\ref{sec:ghp}, we choose commuting polynomial blocks $A$ and $B$ in~\eqref{eq:bb} directly as quantum checks. In the hypergraph-product (HGP) approaches of Section~\ref{sec:hp}, we first design a sparse classical constituent $H$, and only then form the quantum checks using~\eqref{eq:hgp}. Thus changing a polynomial entry of a commuting quantum check is not the same operation as changing the classical parity-check matrix used in an HGP construction.

The hypergraph-product construction~\cite{TillichZemor2014} gives the following parameters. In the square hypergraph product, a constituent $M\times M$ matrix $H$ with right and transpose kernel dimension $r$ and positive distances $d_R,d_T$ gives $n=2M^2$, $k=2r^2$, and $d_Q=\min(d_R,d_T)$.  When $H$ has equal row and column weight, each quantum-check row has twice that weight.  This is the practical appeal of choosing the constituent first: once its kernel distance is established, the HGP distance follows from the construction.

There is also a simple connection between polynomial supports and graph structure.  For a cyclic support $S=\{s_1,\ldots,s_w\}\subset\Z_L$, the circulant Tanner graph has no four-cycles precisely when the directed differences $s_i-s_j$ ($i\ne j$) are all distinct.  This makes short-cycle screening inexpensive; it should not be mistaken for a distance certificate.

\section{Lifted-product codes: root-controlled constructions}\label{sec:ghp}
An observation in the B1 construction of Panteleev and Kalachev~\cite{PanteleevKalachev2021} suggests how polynomial roots can guide the design of sparse quantum checks. Their commuting-block construction uses
\[
 A_{\mathrm{B1}}=x^{27}I_7+x^{54}S+S^2,\qquad
 B=(1+x+x^6)I_7,
\]
where $S^7=I_7$ and the polynomial entries are circulants of size $63$. It gives the quantum code $[[882,24,24]]$. Writing $B=b(x)I_7$, we observed that $b(x)$ divides $\det A_{\mathrm{B1}}(x)$. The common roots identify polynomial components in which both blocks may have rank deficiencies, and these deficiencies determine the quantum dimension once their constituent ranks are known.

This observation raises a constructive question: instead of choosing sparse polynomial entries and only afterward finding their common roots, can we prescribe the root contributions first, then select sparse entries that realize them? The relevant quantity is not merely whether a determinant vanishes at a chosen root, but the rank of the polynomial matrix at that root. This gives a single root-controlled construction principle, implemented through complementary ways of selecting sparse polynomial entries. We may use a determinant identity to impose structured root conditions, as in Section~\ref{subsec:determinant-screen}, or prescribe the finite-field constituent ranks directly, as in Section~\ref{subsec:Bother}. In either case, the design objectives may include different lengths, smaller check weights, favorable Tanner graphs, or improved logical distance. The prescribed root contributions control the dimension; the other properties require separate verification.

To formulate the framework, let $N$ be odd, put $R_N=\F_2[x]/(x^N+1)$, and let $S$ be the $m\times m$ cyclic permutation matrix, with $(S^j)_{r,c}=1$ if and only if $r\equiv c+j\pmod m$ (zero-based indices), so $S^m=I_m$. Choose short polynomials $a_0,\ldots,a_{m-1},b\in R_N$ and form
\begin{equation}\label{eq:Bgeneral}
 A(x)=\sum_{j=0}^{m-1}a_j(x)S^j,\qquad B(x)=b(x)I_m.
\end{equation}
Since $A$ and $B$ commute, the LP checks in~\eqref{eq:bb} satisfy CSS orthogonality. For odd $N$, the CRT dimension formula of Panteleev and Kalachev~\cite[Prop.~2]{PanteleevKalachev2021} reduces in the square-matrix case to the expression below. Related dimension results for two-block and group-algebra codes appear in~\cite{WangLinPryadko2023,LinPryadko2024}.
\begin{equation}\label{eq:Bdim}
 \boxed{\displaystyle k=2\sum_{f\mid\gcdp(b,x^N+1)}
 \bigl(m-\rank(A\bmod f)\bigr)\deg f.}
\end{equation}
Here $f$ runs over the distinct monic irreducible factors of the displayed gcd, and $A\bmod f$ is the $m\times m$ matrix over $\F_2[x]/(f)$ obtained by reducing each polynomial entry modulo $f$. We use this known formula as a construction tool: the roots of $b$ indicate where the dimension may arise, while the constituent ranks determine the contributions precisely. Choosing these ranks is only the algebraic first step: the sparse representatives must still be assessed for check weight, Tanner cycles, and nontrivial logical distance.

\subsection{Determinant-guided constructions: from B1 to prescribed polynomial factors}
\label{subsec:determinant-screen}
The B1 observation leads to a structured way of prescribing root contributions using the determinant. In particular, replacing $x^{27}$ by $x+x^8$ preserves the reduction of the relevant coefficient modulo $b(x)=1+x+x^6$, since
\[
 x^{27}\equiv x+x^8\pmod{b(x)}.
\]
The resulting matrix therefore retains the same root reductions at the factors of $b$ while changing the binary support. This modification produces a code with the same length and dimension as B1, but with exact quantum distance $32$ instead of $24$. The example illustrates the purpose of determinant-guided selection: use common factors to preserve the desired algebraic conditions, then exploit the freedom in sparse polynomial representatives. The determinant alone does not establish the constituent nullities, Tanner girth, or quantum distance.

\paragraph{From the B1 observation to the determinant criterion.}
In the structured subfamily $A=a_0(x)I_m+a_1(x)S+S^2$, $B=b(x)I_m$, the determinant can be calculated without expanding the binary circulants, using the resultant identity
\begin{equation}\label{eq:det-resultant}
 \det A(x)=\operatorname{Res}_z(z^m+1,a_0(x)+a_1(x)z+z^2).
\end{equation}
The resultant of two polynomials is the determinant of their Sylvester matrix; equivalently, for a monic first polynomial, it is the product of the values of the second polynomial at the roots of the first, counted with multiplicity~\cite[Chap.~3]{CoxLittleOShea2015}. Thus (\ref{eq:det-resultant}) expresses $\det A(x)$ through the $m$-th roots of unity, since $S$ is the cyclic permutation matrix of order $m$.

This identity suggests a concrete way to choose the polynomial entries. Fix an irreducible factor $f$ of $x^N+1$ and one of its roots $\alpha$. We first decide at which $m$-th roots of unity $z$ we want
\[
 a_0(\alpha)+a_1(\alpha)z+z^2=0.
\]
Each such vanishing value makes the corresponding eigenvalue of $A(\alpha)$ zero, giving a candidate rank deficiency at $f$. We then seek monomials or binomials $a_0(x),a_1(x)$ whose reductions modulo $f$ realize these prescribed values. This is the same freedom used in the B1 substitution: the desired polynomial reductions can be retained while the binary check supports change. The resultant identifies where rank deficiencies can occur, but the ranks and multiplicities of all common root components must still be determined. Neither the resulting Tanner graph nor the quantum distance follows from the resultant condition.

\paragraph{First principal construction: order seven and a direct B1 comparison.}
With $R=\F_2[x]/(x^{63}+1)$ and $b=1+x+x^6$, the original and modified blocks are
\begin{align*}
 A_{\mathrm{B1}}&=x^{27}I_7+x^{54}S+S^2,\\
 A_7&=(x+x^8)I_7+x^{54}S+S^2,\qquad B=bI_7.
\end{align*}
Binary rank calculations give the modified code $[[882,24,32]]$ with quantum-check row weight seven and no Tanner four-cycles. The exhaustive search through weight $31$ completed all $469$ tasks, with exact manifest coverage, no reported nontrivial logical operators, and $2{,}611{,}384{,}523{,}437$ explored nodes. An independently verified weight-$32$ nonstabilizer gives the matching upper bound. The computer-assisted certificate therefore establishes the \emph{exact} distance
\[
 \boxed{[[882,24,32]].}
\]
The numerical conclusion depends on the correctness of the exhaustive-search algorithm as well as the task audit; completion markers alone are insufficient. The original B1 code~\cite{PanteleevKalachev2021,Lee2026QEDist} has exact distance $24$ and check-row weight six. Thus the distance improvement is at identical length and dimension, at the cost of one additional check entry per row. No decoding-performance advantage is asserted.

\paragraph{Second principal construction: order nine and a different sparse pattern.}
The same root-prescription idea also accommodates a different permutation order and a different distribution of binomial entries.  With $S^9=I_9$, set
\[
 A_9=(x^2+x^9)I_9+(x^2+x^4)S+S^2,\qquad
 B=(1+x+x^6)I_9,
\]
again over $\F_2[x]/(x^{63}+1)$.  Here both $I_9$ and $S$ coefficients are binomials, giving quantum-check row weight eight. Direct calculations give $\rank H_X=\rank H_Z=555$, hence dimension $24$, and no Tanner four-cycles. A complete weight-$30$ search on both CSS sides finished all $11{,}434$ X and $11{,}530$ Z tasks, with exact manifest coverage and no nontrivial logical operators of weight at most $30$; the archived executions report $16{,}665{,}474{,}656{,}069$ search nodes in total. Because every check column has odd weight, each kernel word has even weight, so $d_X,d_Z\ge32$. Independently verified weight-$32$ nonstabilizers on both sides give
\[
 \boxed{[[1134,24,32]],\qquad d_X=d_Z=32.}
\]
This computer-assisted exact distance relies on the completeness and correctness of the exhaustive enumeration, in addition to the independently audited task records and logical witnesses. The construction shows that root-controlled design extends beyond the order-seven B1 architecture: two matrix coefficients can be binomials while preserving the desired dimension and sparse Tanner graph. Its length differs from B1, so it is not a matched-length improvement claim.

\subsubsection*{A matched-length comparison with the B3 construction}
The same root-guided principle also extends beyond the three-term matrices considered above. The published B3 code of Panteleev and Kalachev~\cite{PanteleevKalachev2021} uses $R=\F_2[x]/(x^{127}+1)$, $B=gI_5$ with $g=1+x+x^7$, and a sparse $5\times5$ polynomial matrix. It is natural to ask whether its common root contributions can be retained while replacing selected monomial entries by binomials. Here is a second matched-length comparison, complementary to B1.

We write $A_{\mathrm{B1}}$ and $A_{\mathrm{B3}}$ for the published comparison matrices, $A_7$ and $A_9$ for our cyclic-order seven and nine constructions, and $A_{\mathrm{B3}}^{\mathrm{mod}}$ for the successful B3-derived modification. The distinct B3-derived matrix with a short logical operator will be denoted $A_{\mathrm{B3}}^{\mathrm{short}}$.

Under the convention that a polynomial entry $x^e$ represents a circulant shift by $e$, the original B3 matrix and our modification are
{\setlength{\arraycolsep}{3pt}
\[
\begin{aligned}
 A_{\mathrm{B3}}&=\begin{pmatrix}
 1&0&x^{51}&x^{52}&0\\
 0&1&0&x^{111}&x^{20}\\
 1&0&x^{98}&0&x^{122}\\
 1&x^{80}&0&x^{119}&0\\
 0&1&x^5&0&x^{106}
 \end{pmatrix},\\[3pt]
 A_{\mathrm{B3}}^{\mathrm{mod}}&=\begin{pmatrix}
 x^{40}+x^{51}&0&x^{51}&x^{52}&0\\
 0&x^{40}+x^{51}&0&x^{111}&x^{20}\\
 1&0&x^{98}&0&x^7+x^{120}\\
 1&x^{80}&0&x^{44}+x^{85}&0\\
 0&1&x^{32}+x^{71}&0&x^{106}
 \end{pmatrix}.
\end{aligned}
\]
}
Both give commuting CSS checks $H_X=[A\ B]$, $H_Z=[B^T\ A^T]$ with length $1270$ and dimension $28$. In the modified code, the binary ranks are $621$ on both sides, the quantum-check row weight is seven (rather than six for B3), and the Tanner graphs have no four-cycles. Although
\[
 \gcd(\det A_{\mathrm{B3}},x^{127}+1)=g,\qquad
 \gcd(\det A_{\mathrm{B3}}^{\mathrm{mod}},x^{127}+1)=(x+1)g,
\]
the additional factor $x+1$ contributes no quantum dimension because $g(1)=1$. At a root $\alpha$ of $g$, $A_{\mathrm{B3}}^{\mathrm{mod}}(\alpha)$ has rank three over $\F_{128}$; its right and transpose kernels are $[5,2,4]$ MDS codes. These two rank deficiencies over a degree-seven factor explain $k=28$.

For the modification, completed exhaustive searches on both logical types exclude weights through $29$ ($110$ audited tasks), yielding $d_Q\ge30$; an explicitly verified weight-$64$ logical operator supplies the upper bound. Applying the same search method to original B3 excludes weights through $25$ ($62$ audited tasks), improving the original lower bound $16$ and the later bound $24$ of Lee~\cite{Lee2026QEDist} to $26$, while retaining the published upper bound $46$. These are \emph{certified lower-bound comparisons}, not a proof that the modified code has larger actual minimum distance: the B3 search stopped at a lower threshold. The additional binomial terms increase the check weight by one. This example shows that prescribing common roots can yield a promising code also in a more general sparse polynomial matrix, beyond the $a_0I_m+a_1S+S^2$ pattern.
\FloatBarrier
\begin{table}[htbp]
\centering\small
\caption{Matched length and dimension at $N=127$. Both distance intervals are computer-assisted lower bounds paired with explicit or previously reported upper bounds; neither minimum distance is asserted to be exact. The lower-bound searches used different thresholds and computational effort.}
\label{tab:B3comparison}
\begin{tabular}{@{}lccc@{}}\toprule
Construction & Quantum parameters & Check row wt. & Search exclusion\\\midrule
Original B3 & $[[1270,28,26\le d_Q\le46]]$ & 6 & $\mathrm{wt}\le25$\\
Binomial modification & $[[1270,28,30\le d_Q\le64]]$ & 7 & $\mathrm{wt}\le29$\\\bottomrule
\end{tabular}
\end{table}
\FloatBarrier

\paragraph{Further determinant-guided constructions with five polynomial blocks.}
The same root-controlled method produces examples at rather different circulant periods while retaining $S^5=I_5$.

\emph{A small example with exact distance.} For $N=15$, choose
\[
 A=(x^4+x^6)I_5+(x+x^6)S+S^2,\qquad B=(1+x+x^4)I_5.
\]
A separate optimization-based exact-distance calculation yields $[[150,16,8]]$, with check-row weight eight and no Tanner four-cycles. This gives a short, fully specified example of the construction, although its minimum distance is modest.

\emph{A larger example with additional distance analysis.} For $N=255$, take
\[
 A=(x+x^3)I_5+(1+x^{17})S+S^2,\qquad B=(1+x^{10}+x^{21})I_5.
\]
Its checks also have row weight eight and no Tanner four-cycles, and define
\[
 \boxed{[[2550,32,d_Q]],\qquad 32\le d_Q\le56.}
\]
This example is not singled out as a parameter improvement over B1 or B3. Rather, it permits an informative analysis of the relation between the prescribed root components and logical distance. The same analytical tools can in principle be considered for other LP constructions, though their effectiveness depends on the code.

\paragraph{Algebraic tools for analyzing quantum distance.}
The preceding constructions suggest several inexpensive algebraic tests that complement a full quantum-distance search. Cofactor-based constructions, familiar from classical quasi-cyclic LDPC codes~\cite{MacKayDavey2001,SmarandacheVontobel2012}, can yield explicit kernel vectors and hence possible upper bounds on quantum distance, \emph{provided} the vectors are shown to represent nontrivial logical operators. Such an upper bound may be uninformative when the resulting vectors are heavy; the cited classical distance results do not by themselves establish quantum logical-distance bounds. Conversely, quotient-code projections can provide lower bounds when the projections collectively detect every nontrivial logical component. Even then, short logical operators in the quotient codes can make the bound weak.

These are complementary screening techniques rather than universal distance estimates. A good preliminary bound can narrow the required certification search, whereas a weak bound indicates that another tool is needed. We illustrate this distinction through the length-$2550$ construction and, for quotient codes, compare its behavior with the shorter examples.

\paragraph{Common factors and constituent ranks: the length-$2550$ example.}
Write $F=x^{255}+1$ and $b=1+x^{10}+x^{21}$.  The factorization
\[
 \begin{aligned}
 b(x)&=g_8(x)h_{13}(x),\\
 g_8(x)&=1+x^2+x^3+x^4+x^8,\\
 h_{13}(x)&=1+x^2+x^3+x^7+x^8+x^9+x^{13}
 \end{aligned}
\]
is particularly useful: $g_8$ is an irreducible primitive polynomial of degree eight dividing $F$, whereas $h_{13}$ is relatively prime to $F$.  Direct polynomial calculation gives
\[
 \gcdp(\det A,b)=\gcdp(b,F)=g_8.
\]
This identifies precisely where $A$ and $B$ can share a rank deficiency.  More care is needed than simply reading off the gcd degree: at a common root of $g_8$, the $5\times5$ matrix $A$ must also be evaluated at the five eigenvalues of $S$.  The defining coefficients make it vanish at two compatible permutation eigenvalues. Consequently there are $16$ common zero character components, arranged in two Frobenius orbits of eight, and each CSS check has a rank deficiency of $16$. Thus
\[
 \rank H_X=\rank H_Z=1275-16=1259,\qquad
 k=2550-2(1259)=32.
\]
This is the constructive advantage of prescribing polynomial factors: the quantum dimension is predicted by small constituent calculations before expanding the full binary matrices.

\paragraph{Single-component and mixed-component logical operators.}
The factorization of $b$ also gives a useful first family of logical operators. Because $h_{13}$ is invertible modulo $F$, multiplication by $b$ has the same kernel as multiplication by $g_8$, namely the binary $[255,8,128]$ simplex code. Hence a nonzero word in this cyclic kernel has weight $128$. Placing such a word in one of the $B$-associated polynomial components gives a kernel vector of the full check; the verified nonstabilizer representatives in this family provide the upper bound $d_Q\le128$. This construction is easy to describe, but it samples only a restricted class of logical operators.

The equation $Au+bv=0$ allows more general vectors in which both $u$ and $v$ are nonzero and their contributions cancel. Searching these mixed-component solutions and reducing their weight by adding stabilizers produced verified $X$- and $Z$-logical operators of weight $56$, whose supports occupy nine of the ten circulant blocks. Therefore
\[
 d_Q\le56.
\]
The lesson is that the minimum weight of the cyclic constituent $\ker b$ need not determine the quantum distance: lighter logical operators may result from cancellations between polynomial blocks. Repeated heuristic searches found weight-$56$ representatives, but do not establish that $56$ is the exact distance.

\paragraph{Quotient-code projections and their limitations.}
For a quotient-code lower bound to apply, its projections must collectively detect every nontrivial logical class of the original code. This condition is separate from the size of the bound: even valid projections can be unhelpful when the quotient codes contain short logical operators. In the present example, the order of $S$ is five and $5\mid255$, giving a useful reduction. The two Frobenius orbits supporting the logical components are trivial on appropriate cyclic subgroups $K_1,K_2$ of order five in the underlying translation group.  Summing coordinates over cosets of each $K_j$ defines a binary linear projection $P_j$ from the length-$2550$ check system to a two-block cyclic CSS check of length $510$.  These projections preserve the kernel condition, send stabilizers to stabilizers, and do not increase Hamming weight.  Moreover, every nontrivial logical operator has a nontrivial projection under at least one of the two maps, since the two character orbits account for all logical components.  It follows that
\begin{equation}\label{eq:quotient-screen}
 d_Q(H_X,H_Z)\ge \min\{d_Q(Q_1),d_Q(Q_2)\}.
\end{equation}
Here $Q_1$ and $Q_2$ are length-$510$ constituent CSS codes, each encoding $16$ qubits.  Exhaustive searches on both through weight $22$, together with the even-weight property of their kernels, give the independent lower bound $d_Q\ge24$: coset summation preserves the parity of each polynomial weight, and each quotient check column has odd weight. The full-code searches subsequently excluded every nontrivial logical operator through weight $28$ independently on both CSS sides. A further exhaustive $X$-logical search through weight $30$ completed all $2248$ prescribed tasks, covered its search partitions without gaps or overlaps, and reported no logical operators after $313{,}166{,}615{,}025$ search nodes. The even-weight argument (the all-ones vector belongs to both check row spaces), together with the proved $X/Z$ symmetry, therefore yields the current computer-assisted lower bound $d_Q\ge32$. In particular, the weight-$30$ search alone does not constitute a separate $Z$-side computation: that last step uses the established symmetry. The archived task records and audit establish completeness of the reported execution, while the exhaustive exclusion also relies on correctness of the search program. The independently verified weight-$56$ logical witnesses give the upper bound. Hence $32\le d_Q\le56$, without claiming that $56$ is the exact distance.

\begin{designremark}[Quotient-code screening]
Quotient projections can help screen a candidate before full-code distance certification, but their usefulness depends on the quotient distances. For the length-$882$ and length-$1134$ constructions, the natural diagonal subgroup quotients each retain one of the two Frobenius orbits of common roots. Together the two projections detect every nontrivial logical class, and, because coset summation does not increase weight, their distances give valid lower bounds for the original codes. Exact quotient distances are $5$ and $8$ at length $882$, and $8$ and $10$ at length $1134$, giving only $d_Q\ge5$ and $d_Q\ge8$, respectively, compared with the exact full-code distances $32$ and $32$. For example, one length-$126$ quotient of the length-$882$ code has the weight-five logical operator $(1,1+y^6+y^7+y^{12})$. These are logical operators of the \emph{quotients}, not the original codes. The limitation extends to proper subgroup quotients in these examples: no such method improves the length-$882$ bound above $5$, while a length-$378$ quotient of the length-$1134$ code has a verified weight-$18$ logical operator, so even this alternative cannot reach $32$. By contrast, the two length-$510$ quotients above give the useful, though nonsharp, bound $d_Q\ge24$ at length $2550$. Quotient screening therefore supplements, but does not replace, full-code distance certification.
\end{designremark}

\paragraph{The determinant-guided candidates at a glance.}
The examples above were selected by structural conditions rather than by an unrestricted computer search.  Table~\ref{tab:det-status} collects five parameter choices in this part of the study, including the B3-matched construction compared above.  The exact distances and certified intervals record what has actually been established; the remaining unresolved distances are left open.
\begin{table}[htbp]
\centering
\small
\setlength{\tabcolsep}{5pt}
\renewcommand{\arraystretch}{1.16}
\caption{Status of the determinant-guided constructions.  The length-150, length-882 (order-seven), and length-1134 distances are exact.  Two-sided intervals combine computer-assisted lower bounds and explicit upper-bound witnesses.  The length-1270 entry is the certified B3 modification, distinct from the weight-seven counterexample below.}
\label{tab:det-status}
\begin{tabular}{@{}llll@{}}\toprule
Construction & Parameters & Distance status & Role\\\midrule
$m=5,\ N=15$   & $[[150,16,d_Q]]$   & $d_Q=8$ & Small exact example\\
$m=7,\ N=63$   & $[[882,24,d_Q]]$   & $d_Q=32$ & Exact B1 improvement\\
$m=9,\ N=63$   & $[[1134,24,d_Q]]$  & $d_Q=32$ & Exact order-nine example\\
 $m=5,\ N=127$  & $[[1270,28,d_Q]]$  & $30\le d_Q\le64$ & Certified B3 modification\\
$m=5,\ N=255$  & $[[2550,32,d_Q]]$  & $32\le d_Q\le56$ & Quotient-screen example\\\bottomrule
\end{tabular}
\end{table}
\FloatBarrier

We summarize the determinant-guided constructions in the following table, giving the polynomial supports needed to reconstruct their parity-check matrices and compare their parameters.

\paragraph{Reconstructing the determinant-guided examples.} For a concise table, let $E_0;E_1\mid E_b$ denote the supports of $(a_0,a_1;b)$ in $A=a_0I_m+a_1S+S^2$, $B=bI_m$. Here $p_E(x)=\sum_{e\in E}x^e$ denotes the polynomial with support $E$; the same notation is used in the later polynomial-support catalog.

The length-$1270$ modification is specified entry by entry alongside the original B3 matrix above. Unlike the three-term block-circulant patterns summarized in Table~\ref{tab:Bdet}, it uses a more general sparse $5\times5$ polynomial matrix; the code is therefore not encoded by the three supports $E_0;E_1\mid E_b$.

\begin{table}[htbp]\centering\footnotesize
\caption{Reconstructable determinant-guided constructions and their evidence status. Exact distances and two-sided certified bounds are kept distinct. P denotes a principal construction, A an additional illustrative construction, E an exploratory construction, and Ref. a published reference code.}
\label{tab:Bdet}
\begin{tabularx}{\textwidth}{@{}r r X l r c@{}}\toprule
$m$ & $N$ & $E_0;E_1\mid E_b$ & $[[n,k,d_Q]]$ & Row wt. & Role\\\midrule
5 & 15 & $\{4,6\};\{1,6\}\mid\{0,1,4\}$ & $[[150,16,8]]$ & 8 & A\\
7 & 63 & $\{27\};\{54\}\mid\{0,1,6\}$ & $[[882,24,24]]$ & 6 & Ref.\\
7 & 63 & $\{1,8\};\{54\}\mid\{0,1,6\}$ & $[[882,24,32]]$ & 7 & P\\
9 & 63 & $\{2,9\};\{2,4\}\mid\{0,1,6\}$ & $[[1134,24,32]]$ & 8 & P\\
5 & 255 & $\{1,3\};\{0,17\}\mid\{0,10,21\}$ & $[[2550,32,32\le d_Q\le56]]$ & 8 & E\\\bottomrule
\end{tabularx}
\end{table}
\FloatBarrier

\paragraph{Why some determinant-preserving substitutions fail.}
Preserving the determinant constituents or dimension can hide very short relations among the columns of $A$.  For example, at $N=127$ let $g=1+x+x^7$ and $B=gI_5$.  The following matrix is a binomial modification of the B3 block pattern:
\[
{\setlength{\arraycolsep}{3pt}\displaystyle
 A_{\mathrm{B3}}^{\mathrm{short}}=\begin{pmatrix}
 1&0&x^{51}&x^{47}+x^{101}&0\\
 0&1&0&x^{111}&x^{11}+x^{101}\\
 x^{113}+x^{115}&0&x^{98}&0&x^{122}\\
 1&x^{27}+x^{45}&0&x^{119}&0\\
 0&1&x^{78}+x^{83}&0&x^{106}
 \end{pmatrix}.}
\]
Its binary checks have rank $621$ on each CSS side, so $k=28$ at length $1270$. Their rows have weight seven, and their Tanner graphs have no four-cycles. Nevertheless, a very short logical operator can be constructed from the polynomial entries, without relying on a distance search.

\paragraph{The weight-seven logical operator in the preceding example.}
The short logical operator in this length-$1270$ construction is not merely an observation from a computer search. It can be obtained directly from a sparse polynomial relation among the columns of $A_{\mathrm{B3}}^{\mathrm{short}}$.

Indeed, consider
\[
 u=(x^{101},x^{74},x^{123},1,x^{100})^T.
\]
A direct calculation in $R=\mathbb F_2[x]/(x^{127}+1)$ gives
\[
 A_{\mathrm{B3}}^{\mathrm{short}}u
 =(0,0,x^{87}+x^{89}+x^{94}+x^{95},0,0)^T.
\]
The first, second, fourth, and fifth components vanish because their monomial terms cancel in pairs. The remaining component factors as
\[
 x^{87}+x^{89}+x^{94}+x^{95}
 =(1+x+x^7)(x^{87}+x^{88}).
\]
Consequently, setting
\[
 v=(0,0,x^{87}+x^{88},0,0)^T
\]
produces a vector $(u,v)\in\ker H_X$ of weight $5+2=7$.

This vector represents a nontrivial $Z$-logical operator. Indeed, since $H_Z^T=[B^T\ A^T]^T$ and $B=g(x)I_5$, the first five polynomial components of a vector in $\operatorname{rowspan}(H_Z)$ belong to the ideal $\langle g(x)\rangle$. Since that ideal is proper, it contains no monomial. Thus $(u,v)\notin\operatorname{rowspan}(H_Z)$, establishing $d_Q\le7$.

The example reveals the limitation of determinant-preserving substitutions. Although the prescribed common factors control the dimension, the individual polynomial entries may satisfy short relations that are invisible to the determinant calculation. Here five monomial inputs cancel four polynomial equations and leave a residual expression that admits a weight-two completion. This suggests screening candidate matrices for sparse column relations before undertaking a full quantum-distance computation.

This weight-seven example is \emph{different} from the certified length-$1270$ construction compared in Table~\ref{tab:B3comparison}. The two modifications have the same length, dimension, and quantum-check row weight but markedly different distance behavior; prescribed roots alone do not distinguish them.

\paragraph{A minimum-completion screen.}
The preceding example suggests a general way to screen determinant-guided constructions for short logical operators. This amounts to testing a short polynomial vector before performing a full binary distance search.  For $H_X=[A\ bI_m]$ and $u\in R^m$, put
\begin{equation}\label{eq:mincompletion}
 \mu_b(Au)=\min\{\wt(v):v\in R^m,\ b v=A u\},
\end{equation}
where the minimum is $+\infty$ when the equation is unsolvable.  The weight is the total binary coefficient weight of the polynomial components.
\begin{proposition}[Sparse-relation screening bound]\label{prop:sparse-completion}
Suppose a vector $u\in R^m$ admits a minimum-weight completion $v$ in~\eqref{eq:mincompletion}.  If $(u,v)\notin\operatorname{rowspan}(H_Z)$, then the quantum distance satisfies
\[
 d_Q\le\wt(u)+\mu_b(Au).
\]
\end{proposition}
\begin{proof}
In characteristic two, $Au+bv=0$, so $(u,v)\in\ker H_X$.  By hypothesis it is not a $Z$-stabilizer and therefore represents a nontrivial logical operator.  Its physical weight gives the stated upper bound.
\end{proof}
When $b=g$ is an irreducible factor of $x^N+1$ of degree $r$ with $N$ odd, each solvable component equation $gv_j=w_j$ has exactly $2^r$ solutions in $R$; hence the minimum completion of a \emph{fixed} sparse $u$ can be obtained by a small exact enumeration in each component.  This is especially inexpensive for $g=1+x+x^7$, where there are $128$ solutions per solvable component.  The row-space test is essential: a small kernel vector need not be a logical operator.

\paragraph{A design procedure rather than a distance theorem.}
First prescribe the desired common factors and verify their constituent ranks.  Next choose sparse supports and reject repeated support differences or other short Tanner cycles.  Then screen simple monomial and binomial inputs $u$, solve $Au=bv$ for their lightest completions, and reject candidates with verified low-weight logical operators.  Finally certify both CSS logical distances for surviving candidates.  This screen catches the particular failure exhibited above; passing it is \emph{not} sufficient for large distance, because other polynomial inputs and stabilizer cosets may contain lighter logical words.  The resultant and the root calculation guide construction; the sparse-relation test guides avoidance; the distance certificate remains a separate step.
\subsection{Direct root prescription and sparse support selection}\label{subsec:Bother}
The determinant-guided examples demonstrate one way to select the sparse entries of $A$ by controlling their common roots with $b$. We now use the same root-controlled LP method with a different design emphasis: prescribe the constituent ranks directly, then choose sparse supports that allow different circulant periods, check weights, or Tanner graphs. This is not a second construction family. Determinant identities and direct finite-field rank conditions are complementary means of choosing polynomial representatives within~\eqref{eq:Bgeneral}.

For the examples here, specialize to $m=3$ and write
\begin{equation}\label{eq:polyBB}
 A=a_0(x)I_3+a_1(x)S+a_2(x)S^2,\qquad B=b(x)I_3,\qquad S^3=I_3.
\end{equation}
At each irreducible factor $f$ of $\gcdp(b,x^N+1)$ we can specify the desired rank of $A\bmod f$ and seek monomial or binomial $a_0,a_1,a_2$ meeting that condition. The resulting quantum dimension follows from~\eqref{eq:Bdim}, with $m=3$. Two polynomials that have the same reduction modulo the selected factors can nevertheless have different binary supports: adding a multiple of a prescribed factor changes the polynomial support without changing its reduction there. One must still account for \emph{all} factors common to $b$ and $x^N+1$ to obtain the intended dimension.

\paragraph{Flexibility in circulant periods and support selection.}
The length-$126$ and length-$270$ examples below show how the same prescribed rank pattern can be realized at different lengths. In all the listed three-block examples, $a_2=1$ and
\[
 a_0(x)\equiv a_1(x)\equiv1\pmod{b(x)},\qquad
 A\bmod b=I_3+S+S^2.
\]
This all-ones matrix has rank one over the relevant finite fields. For $N=21$, where $b=1+x+x^3$ has degree three, the dimension formula gives $k=4\deg b=12$ and quantum length $6N=126$; for $N=45$ and $b=1+x+x^4$, it gives $k=16$ and length $270$. The determinant vanishes at these prescribed roots as well, but determinant divisibility alone would not specify the rank-one reduction. The variation lies in the sparse representatives and the properties targeted, not in a different underlying construction method.

The new freedom is combinatorial as well as algebraic. Each $a_i$ occupies a different circulant-block position; placing an extra term in one coefficient rather than another changes check weight and support differences. Short cycles and logical distance may therefore vary even when the prescribed constituent ranks do not. The examples show how direct root prescription, sparse-support selection, and occasionally a cyclic lift can be used together. They also explain why the determinant alone is not a sufficient design criterion.

The next two examples illustrate why support selection cannot be reduced to the root calculation alone. They have explicit polynomial descriptions, but their useful differences only become visible when we compare check weights, Tanner cycles, and logical distances.

\begin{example}[One binomial can be enough]
Set $N=21$ and $b=1+x+x^3$, and choose
\[
A=I_3+(x^5+x^{18})S+S^2,\qquad B=bI_3.
\]
The resulting code has exact parameters $[[126,12,12]]$.  Its check rows have weight seven, its Tanner graph has no four-cycles, and it has $903$ simple six-cycles.  This shows that a single binomial can supply enough flexibility to improve the support while keeping the intended root contributions.

The exponents matter as much as the number of terms.  Keeping $b$ and the block pattern fixed but replacing $x^5+x^{18}$ by $x^{11}+x^{19}$ gives exact $[[126,12,11]]$.  Both checks avoid four-cycles, yet their quantum distances differ.  The second code even has odd-weight logical words, which is a useful reminder that a distance search restricted to even weights is not generally valid.
\end{example}

\begin{example}[Two binomials and a threefold cover]
The next example combines a change in polynomial support with a covering construction.  For $N=45$, take
\[
A=(x^2+x^{23})I_3+(x^{20}+x^{10})S+S^2,
\qquad B=(1+x+x^4)I_3.
\]
The resulting CSS code has exact parameters $[[270,16,22]]$ and check-row weight eight.  The length-$90$ base has $90$ Tanner four-cycles, but the length-$270$ threefold cover removes them without increasing the row weight.  That improvement is visible directly in the graph.  Establishing the quantum distance requires a separate calculation.

For that calculation, the distance certificate handles the $X$- and $Z$-logical quotients separately.  Every column has odd weight, forcing the weight of each kernel word to be even.  An exhaustive exclusion through weight $20$, followed by verified nonstabilizer words of weight $22$, proves the stated distance.  An independent MacWilliams consistency check supports the enumeration.  We keep the detailed certificate in the accompanying distance-certificate archive so that the construction argument remains readable here.
\end{example}

\paragraph{What the examples teach.}
More polynomial terms do not automatically give a better code.  At $N=21$, the two-binomial choice
\[
A=(x^2+x^6)I_3+(x^9+x^{20})S+S^2,\qquad
B=(1+x+x^3)I_3
\]
also gives exact $[[126,12,12]]$ and no four-cycles, but with check-row weight eight and $2{,}184$ six-cycles, compared with weight seven and $903$ six-cycles in the first example.  This comparison is why the design procedure needs several tests.  The root condition sets the dimension, but the number of polynomial terms affects check weight, and the distribution of exponents affects short cycles and logical operators.  No single one of these measurements replaces the others.

\begin{example}[A two-circulant improvement over the published A2 code]\label{ex:A2-improvement}
The root-controlled LP construction also includes the generalized bicycle (two-circulant) case $m=1$, in which the constituent rank condition reduces to a polynomial gcd. Over $R_{63}=\F_2[x]/(x^{63}+1)$, choose
\[
 \begin{aligned}
 a(x)&=1+x+x^4+x^{14}+x^{37},\\
 b(x)&=1+x^2+x^{11}+x^{15}+x^{43}+x^{49},
 \end{aligned}
\]
and let $A=H_a$, $B=H_b$ be their $63\times63$ circulant matrices. The CSS checks are given by~\eqref{eq:bb}. A direct calculation gives
\[
 \gcdp(a,b,x^{63}+1)=
 (x^2+x+1)(x^6+x^5+1)(x^6+x^5+x^4+x^2+1),
\]
a polynomial of degree $14$. Thus $\rank H_X=\rank H_Z=63-14=49$, and the quantum dimension is $126-2(49)=28$. Each quantum check has row weight $5+6=11$.

The published A2 code of Panteleev and Kalachev~\cite{PanteleevKalachev2021} has exact parameters $[[126,28,8]]$ and check-row weight $10$. Our choice yields
\[
 \boxed{[[126,28,10]]}.
\]
An exhaustive search excludes every nonzero word of weight at most $9$ in both check kernels. An explicit nontrivial $Z$-logical operator of weight $10$ is represented by
\[
 u(x)=1+x^5+x^{27}+x^{37},\qquad
 v(x)=x^4+x^{14}+x^{25}+x^{29}+x^{36}+x^{42},
\]
with $a(x)u(x)+b(x)v(x)=0$ in $R_{63}$. Its binary vector is outside $\operatorname{rowspan}(H_Z)$; the corresponding $X$-logical word follows by polynomial inversion and block exchange. Thus the distance is exact. Both constructions have $189$ Tanner four-cycles in each quantum check, so the distance improvement comes with one additional check entry per row, not with a reduction in four-cycles. It does not establish better decoding performance.
\end{example}

\begin{example}[An intermediate exact-distance code]\label{ex:A2-middle}
Another two-circulant choice with $N=63$, quantum-check row weight $11$, and the same dimension $28$ is
\[
\begin{aligned}
 a_{11}(x)&=1+x^3+x^{13}+x^{20}+x^{42},\\
 b_{11}(x)&=1+x+x^{13}+x^{33}+x^{52}+x^{61}.
\end{aligned}
\]
Its common gcd with $x^{63}+1$ has degree $14$. The complete low-weight exclusion and checked nonstabilizer witness from the finite classification establish exact parameters $[[126,28,11]]$. The Tanner graph of either quantum check has $315$ four-cycles, between the $189$ and $441$ counts of the distance-ten and distance-twelve constructions. Thus three sparse representatives at the same length, dimension, and row weight exhibit three distinct distance--cycle tradeoffs.
\end{example}

\begin{example}[A distance-twelve two-circulant code and a restricted optimum]\label{ex:A2-optimum}
A further application of the same root-guided search, still with one five-term and one six-term polynomial, gives
\[
\begin{aligned}
 a_{12}(x)&=1+x^3+x^{13}+x^{20}+x^{42},\\
 b_{12}(x)&=1+x+x^{18}+x^{19}+x^{44}+x^{50}
\end{aligned}
\qquad\pmod{x^{63}+1}.
\]
Here $a_{12}(x)$ is the second polynomial of the published A2 construction.  Their common factor is
\[
 \gcdp(a_{12},b_{12},x^{63}+1)
 =(x^2+x+1)(x^6+x^5+1)(x^6+x^5+x^4+x+1),
\]
which has degree $14$. The two binary checks therefore have rank $49$, give $k=28$, and have row weight $11$.  A complete low-weight search finds no nontrivial logical operator of weight less than $12$, while a verified $Z$-logical operator of weight $12$ is represented by
\[
\begin{aligned}
 u(x)&=1+x^{27}+x^{43}+x^{56},\\
 v(x)&=x^2+x^9+x^{22}+x^{29}+x^{34}+x^{42}+x^{47}+x^{60}.
\end{aligned}
\]
It satisfies $a_{12}u+b_{12}v=0$ modulo $x^{63}+1$ and lies outside $\operatorname{rowspan}(H_Z)$. The corresponding $X$-logical operator of weight $12$ follows by polynomial inversion and block exchange. Thus this code has exact parameters
\[
 \boxed{[[126,28,12]]}.
\]
It has $441$ Tanner four-cycles in either quantum check, rather than the $189$ of the preceding $[[126,28,10]]$ code. The larger exact distance is therefore obtained with the same row weight but a less favorable four-cycle count; no decoding comparison is implied.
\end{example}

\paragraph{A complete classification at fixed check-row weight.}
The finite classification uses the cyclic factorization of $x^{63}+1$ to enumerate pairs satisfying
\[
 \wt(a)=5,\qquad \wt(b)=6,\qquad
 \deg\gcdp(a,b,x^{63}+1)=14.
\]
Independent cyclic shifts and multiplier permutations $x\mapsto x^j$, with $\gcd(j,63)=1$, preserve the quantum-code parameters. After these equivalences there are $4{,}034$ classes, represented by $141{,}966$ pairs up to independent shifts. Computer-assisted exhaustive logical-distance searches and independently checked nonstabilizer witnesses give the following \emph{restricted} result: the largest distance is $12$, attained in exactly one equivalence class; fourteen further classes have exact distance $11$, including Example~\ref{ex:A2-middle}. Among classes with at most $189$ Tanner four-cycles, the largest distance is $10$, attained by Example~\ref{ex:A2-improvement}. In the more restrictive five-plus-five-term family, the previously completed classification (see the five-plus-five-term classification in the research archives) gives $d_Q\le8$ for all pairs of dimension $28$. These are finite-family statements, not upper bounds for arbitrary sparse $[[126,28,d_Q]]$ CSS codes. The source programs, class distributions, low-weight exclusion logs, and verified witnesses are retained in the accompanying research archives.

\paragraph{Construction procedure for root-controlled supports.}
For the three-block root-prescription examples, a practical order for making these choices starts with the desired constituent roots, but it deliberately ends with a separate quantum-distance calculation; neither the root condition nor a favorable Tanner graph can replace that last step.
\begin{enumerate}[label=\textbf{\arabic*.}]
\item Choose $N$, a desired factor $f$ of $x^N+1$, and a sparse polynomial $b$ divisible by $f$.  If $b$ has other common factors with $x^N+1$, account for them as well.
\item Prescribe the reductions of $a_0,a_1,a_2$ modulo $f$ to obtain the desired constituent rank.  Look for sparse representatives with those reductions; adding a multiple of $f$ changes the polynomial support without changing the selected reduction.
\item Expand the resulting circulant blocks and record their row and column weights and four-cycle counts. If four-cycle-free checks are required, reject supports with repeated differences; otherwise compare the resulting graph properties explicitly. When useful, compare six-cycle counts as well.
\item Compute the binary ranks and check $H_XH_Z^T=0$.  The root calculation is a useful design screen, but the final parameters must agree with the full checks.
\item Certify both the $X$- and $Z$-logical distances, rather than just the distances of the two check kernels.  A low-weight kernel word may be a stabilizer; an exact claim requires a nontrivial logical witness and exclusion of lighter logical words.
\end{enumerate}

\paragraph{Representative polynomial choices.}\label{sec:basicbcatalog}
For the root-controlled examples in this subsection write $p_E(x)=\sum_{e\in E}x^e$ and $A=a_0I_3+a_1S+a_2S^2$, $B=bI_3$. In the table, an expression $E_0;E_1;E_2\mid E_b$ denotes the \emph{exponent supports} of $(a_0,a_1,a_2;b)$; e.g., $\{0\}$ denotes the constant polynomial $1$. Each row is therefore a complete polynomial specification.
\begin{table}[htbp]\centering\footnotesize
\caption{Polynomial-support choices in the three-block commuting construction. All displayed distances are exact. The examples share a construction architecture but differ in supports, weight, six-cycle counts, and logical distance.}
\label{tab:Bbasic}
\begin{tabularx}{\textwidth}{@{}r X l r c@{}}\toprule
$N$ & $E_0;E_1;E_2\mid E_b$ & $[[n,k,d_Q]]$ & Row wt. & Role\\\midrule
21 & $\{0\};\{5,18\};\{0\}\mid\{0,1,3\}$ & $[[126,12,12]]$ & 7 & P\\
21 & $\{0\};\{11,19\};\{0\}\mid\{0,1,3\}$ & $[[126,12,11]]$ & 7 & A\\
21 & $\{2,6\};\{9,20\};\{0\}\mid\{0,1,3\}$ & $[[126,12,12]]$ & 8 & A\\
45 & $\{2,23\};\{10,20\};\{0\}\mid\{0,1,4\}$ & $[[270,16,22]]$ & 8 & P\\\bottomrule
\end{tabularx}
\end{table}
\FloatBarrier
The two length-$126$ distance-twelve constructions do not have the same check weight or six-cycle count: the one-binomial presentation has $903$ six-cycles and row weight seven, whereas the two-binomial presentation has $2184$ six-cycles and row weight eight. The $[[126,12,11]]$ row is included to show the effect of exponent placement on the quantum distance even when the prescribed root data and four-cycle exclusion are unchanged.

\paragraph{Further matched-length improvements over A1 and B2.}
The same design principle also improves the published A1 and B2 examples~\cite{PanteleevKalachev2021} without increasing their check-row weights or introducing Tanner four-cycles. For A1, work over $\F_2[x]/(x^{127}+1)$ and keep the original
\[
 a=1+x^{15}+x^{20}+x^{28}+x^{66},
\]
but use $b'=1+x^{21}+x^{25}+x^{94}+x^{100}$. Both circulants have weight five and their common gcd has degree $14$. The resulting code has row weight $10$, no four-cycles, and the \emph{exact} parameters
\[
 \boxed{[[254,28,24]].}
\]
The final coset-window search excluded nontrivial logicals through weight $22$: all $500$ Case A tasks and $50$ Case B tasks completed with exact partition coverage, zero hits, and $21{,}982{,}718{,}063{,}528$ reported search nodes. Using the proved $X/Z$ correspondence and the even-weight property gives $d_Q\ge24$; independently checked weight-$24$ X and Z nonstabilizers give equality. The same specialized method certifies \emph{exact} distance $20$ for published A1, tightening its earlier reported interval $14\le d_Q\le20$. Thus our A1 modification strictly improves the exact distance at unchanged check weight and four-cycle count. As with the other exhaustive certificates, the result depends on the correctness of the enumeration algorithm, not solely its task audit.

For B2, over $\F_2[x]/(x^{63}+1)$ with $S^7=I_7$, take
\[
 A_{\mathrm{B2},8}=(1+x^{14})I_7+x^{52}(S+S^2+S^4),
 \qquad B=(1+x+x^6)I_7.
\]
The resulting code has \emph{exact} parameters
\[
 \boxed{[[882,48,24]]},
\]
with quantum-check row weight eight, column weights three and five, and no Tanner four-cycles. These are the same sparsity and four-cycle properties as the published B2 code $[[882,48,16]]$. The exact lower bound follows from a computer-assisted exclusion through weight $22$ and the even-weight property (all check columns have odd weight), using a rank-$48$ projection onto logical classes of a smaller generalized-bicycle constituent. Complementary projection pairs, a finite case split, and meet-in-the-middle completions reduce the proof to $2{,}478{,}176$ auditable subproblems; an independently verified weight-$24$ logical operator supplies the upper bound. The archived computation reports complete coverage and no lower-weight logicals. This result improves the exact quantum distance by eight without increasing check weight.

A separate exploratory weight-nine substitution for B2 replaces the coefficient $1$ of $S$ in the published matrix by $x^3+x^{32}$, giving a verified upper bound $32$ and the certified interval $12\le d_Q\le32$. We do not present that exploratory candidate as a distance improvement. In the restricted family of five monomial coefficients at distinct $S$-positions with row weight eight, a complete classification gives twelve rank-preserving classes, each possessing a weight-$16$ logical operator. The binomial coefficient in $A_{\mathrm{B2},8}$ escapes this monomial obstruction \emph{without increasing total check weight}.

\paragraph{Matched-length comparisons with published constructions.}
Table~\ref{tab:PK-comparison} summarizes the distance gains and their sparsity costs. These are minimum-distance comparisons only; no ranking of performance under iterative decoding is implied. In the B3 comparison the certified intervals overlap, so the stronger lower bound alone does not establish a strict improvement in the unknown exact distance.
\begin{table}[htbp]
\centering\footnotesize
\setlength{\tabcolsep}{4pt}
\renewcommand{\arraystretch}{1.15}
\caption{Root-controlled LP codes compared with the Panteleev--Kalachev benchmarks~\cite{PanteleevKalachev2021}. $w$ denotes check-row weight, and $C_4$ the number of Tanner four-cycles per CSS check. Distances shown as integers are exact; intervals are certified lower and verified upper bounds. A1 and B1 were originally reported with intervals $14\le d_Q\le20$ and $18\le d_Q\le24$; the exact values were certified here and by Lee~\cite{Lee2026QEDist}, respectively. The B3 bound $26$ is from the present search (original interval $16\le d_Q\le46$). The B3 intervals overlap and do not prove a strict improvement of the unknown exact distance.}
\label{tab:PK-comparison}
\begin{tabularx}{\textwidth}{@{}l l l X c c@{}}\toprule
PK code & $d_Q$ (PK) & Our code & $d_Q$ (ours) & $w$: PK $\to$ ours & $C_4$: PK $\to$ ours\\\midrule
A1 $[[254,28]]$ & $20$ & A1$'$ & $24$ & $10\to10$ & $0\to0$\\
A2 $[[126,28]]$ & $8$ & A2$'_{10}$ & $10$ & $10\to11$ & $189\to189$\\
A2 $[[126,28]]$ & $8$ & A2$'_{11}$ & $11$ & $10\to11$ & $189\to315$\\
A2 $[[126,28]]$ & $8$ & A2$'_{12}$ & $12$ & $10\to11$ & $189\to441$\\
B1 $[[882,24]]$ & $24$ & $A_7$ & $32$ & $6\to7$ & $0\to0$\\
B2 $[[882,48]]$ & $16$ & $A_{\mathrm{B2},8}$ & $24$ & $8\to8$ & $0\to0$\\
B3 $[[1270,28]]$ & $26\le d_Q\le46$ & $A_{\mathrm{B3}}^{\mathrm{mod}}$ & $30\le d_Q\le64$ & $6\to7$ & $0\to0$\\\bottomrule
\end{tabularx}
\end{table}
\FloatBarrier

\section{Hypergraph-product codes: sparse cyclic constituents}\label{sec:hp}
\subsection{Permutation-block lifts of cyclic constituents}\label{sec:hplifts}
\subsubsection{From a cyclic check to a permutation-block lift}
Our objective throughout this paper is to use the algebraic structure of cyclic codes to construct sparse quantum CSS codes with controlled dimensions and useful minimum distances. The challenge is to introduce enough flexibility into the parity-check matrices to improve their Tanner graphs and code parameters without losing the algebraic information that makes the constructions manageable.

In the preceding LP constructions, this flexibility comes from choosing sparse polynomial entries in commuting matrices while prescribing their root contributions. We now pursue a different possibility: starting with a sparse cyclic parity-check polynomial, we replace its scalar terms by permutation blocks. This preserves the number of polynomial terms while providing additional freedom in how the corresponding circulant blocks are connected. The resulting matrix need not define the same classical code, however, so we must determine which kernel components are preserved and which additional components arise.

The central question is whether this additional freedom can produce better constituent codes for hypergraph-product constructions while retaining sufficient algebraic control over their dimensions and distances.

Unlike the preceding LP approach, which constructs quantum parity-check matrices directly through the commuting-block construction~\eqref{eq:bb}, the permutation-block approach begins with a classical parity-check matrix and uses it as a constituent of the hypergraph-product construction~\eqref{eq:hgp}. Our aim is therefore to obtain sparse classical constituents with useful kernel dimensions and distances, while controlling their Tanner-graph properties.

To illustrate the starting point, consider the cyclic polynomial
\[
h(x)=1+x+x^5
\]
over $\F_2[x]/(x^{21}+1)$. Its circulant parity-check matrix defines a binary cyclic code with parameters $[21,5,10]$. Using this matrix as the constituent $H$ in the square hypergraph-product construction~\eqref{eq:hgp} gives a quantum code with parameters
\[
[[882,50,10]].
\]

We now ask whether the same three polynomial terms can be used to construct a different, potentially more useful classical constituent. Instead of associating each term with a scalar circulant, we introduce permutation blocks and form
\[
H(x)=I_4+xP+x^5Q,
\]
where $P$ and $Q$ are permutation matrices. The resulting constituent is larger, but the number of nonzero entries in each row and column remains three. Its kernel and Tanner graph must be analyzed anew; they are not determined solely by the original cyclic polynomial.

Once the new constituent has been constructed and its parameters established, we again apply the square hypergraph-product construction~\eqref{eq:hgp} to obtain the quantum CSS code. This illustrates a new design choice, not a matched-length distance improvement: the lift may change both the connections in the Tanner graph and the classical code itself.

More generally, starting from $h(x)=\sum_jx^{s_j}$, assign a permutation matrix $P_j$ to each term and form
\begin{equation}\label{eq:cover}
A(x)=\sum_jx^{s_j}P_j\quad\bmod(x^L+1).
\end{equation}
Unlike the scalar coefficients in a cyclic check, these permutation matrices need not commute. Their additional freedom can separate connections that would otherwise participate in short Tanner cycles. Because permutation matrices preserve the all-ones vector, the blockwise-constant copy of the original cyclic kernel is always present. Additional kernel components may also appear, however. The two questions are therefore distinct: what has changed in the Tanner graph, and what has changed in the constituent kernel? The examples show why both must be checked before transferring parameters to a quantum code.

There are two useful ways to proceed: preserve exactly the kernel inherited from the cyclic check, or permit additional kernel components and analyze them. The first gives a particularly transparent distance calculation; the second may offer more flexibility in the Tanner graph. The following formula describes the exact-preservation case, while the examples show why both choices are worth considering.

For an odd number of copies, the exact-preservation test is particularly useful because it tells us when the larger matrix has no additional kernel components.  If the scalar kernel has parameters $[L,\kappa,\delta]$ and we use $m$ copies, exact preservation gives
\begin{equation}\label{eq:preserve}
 [[2(mL)^2,\;2\kappa^2,\;m\delta]].
\end{equation}
The quantum rate is then $\kappa^2/(mL)^2$, and it can be very small.  Thus preserving the kernel is valuable when we want a transparent distance argument, but it does not by itself produce a high-rate code.

\begin{example}[A four-copy lift without exact kernel preservation]
For the three taps introduced above, choose $L=21$ and $A(x)=I_4+xP+x^5Q$, where the zero-indexed permutation images are
\[P=(0,2,3,1),\qquad Q=(1,2,0,3).\]
The expanded $84\times84$ constituent has row and column weight three and Tanner girth twelve; its right and transpose kernels have dimension 13 and distance 30.  Its square HGP consequently has exact parameters $[[14112,338,30]]$, check-row weight six, and quantum Tanner girth eight.  Here the additional kernel components are part of the construction rather than an accidental failure of preservation.
\end{example}
\begin{example}[Exact preservation versus additional kernel components]
The opposite choice is to insist that no new kernel components appear.  A five-copy, four-term construction with $L=127$ and taps $(0,3,55,111)$ gives exact $[[806450,450,215]]$ once the complementary rank has been certified.  A different possibility is to exploit additional components but control them algebraically.  The affine/Singer family takes $q=2^h$ with $h$ odd, sets $m=q^2+q+1$, and uses
\[P(t)=qt,\qquad Q(t)=q^2t+1\pmod m,\qquad A=I_m+xP+x^5Q.\]
For this family the dimensions can still be stated explicitly:
\[n=882m^2,\qquad k=2(7q+12)^2.\]
The HGP checks have weight six, and the constituent Tanner graph has girth twelve.  At $q=8$, shortened-kernel enumeration certifies $[[4700178,9248,420]]$.  The point of the large example is that the kernel structure allows a rigorous distance calculation at a scale where direct enumeration of the full binary code is unrealistic; it is not a claim of superior decoding performance.
\end{example}
\paragraph{What the examples teach.}
Removing short cycles and preserving the classical kernel are different goals.  The accompanying cover results identify architectures in which high Tanner girth and exact kernel preservation cannot be achieved simultaneously.  In such cases it is better to check the additional root contributions early, and either account for the resulting kernel components or choose a different permutation family.  A good graph is a reason to continue the construction, not a reason to skip the rank calculation.

\paragraph{Construction procedure for permutation-block lifts.}
The examples separate two questions that should be checked independently: whether the lift removes short Tanner cycles and whether it changes the constituent kernel. The following tests provide a reproducible way to make that distinction.
\begin{enumerate}[label=\textbf{\arabic*.}]
\item Choose the base taps and a permutation-block family; reject short Tanner cycles using compositions of the permutation blocks along candidate closed walks.
\item For an odd number of copies, separate the blockwise-constant subspace from a complementary invariant subspace; test the determinant on the complementary subspace against $x^L+1$.
\item If this determinant is a unit, the kernel is precisely the repeated scalar kernel, so a square HGP has exact parameters from the scalar code. If not, compute the additional kernel components and handle their distances independently.
\item Report the constituent girth and quantum Tanner girth separately, and check both right and transpose kernel distances.
\end{enumerate}
\noindent In the detailed catalogs, P denotes a principal construction, A an additional illustrative construction, and E an exploratory construction whose distance remains incompletely determined. These labels describe the role in our exposition, not a record or performance ranking.

\subsubsection{Reconstructable cover examples}\label{sec:covercatalog}
To compare more than one successful cover, use the following compact notation. An ordered support $(s_0,\ldots,s_{t-1})$ and permutations $(P_0,\ldots,P_{t-1})$ define the binary constituent
$H=\sum_{j=0}^{t-1}x^{s_j}P_j$ over $\F_2[x]/(x^L+1)$. Permutations are specified by their images on zero-based indices.

For the four-copy example, let $\mathcal P_4=(I_4,P,Q)$, with
$P=(0,2,3,1)$ and $Q=(1,2,0,3)$; the ordered support is $(0,1,5)$.
For all five-copy entries use the \emph{same} permutation list
\[
\begin{aligned}
 P_0&=(0,1,2,3,4),&P_1&=(0,2,1,4,3),\\
 P_2&=(1,2,3,0,4),&P_3&=(2,4,1,3,0).
\end{aligned}
\]
For the eleven-copy entry, the five permutations are $P_j(t)=a_jt+b_j\pmod{11}$, with $(a_j,b_j)=(1,0),(5,3),(4,10),(3,2),(9,3)$. The affine/Singer entries all use the rule $m=q^2+q+1$, $P(t)=qt$, $Q(t)=q^2t+1\pmod m$, and $H=I_m+xP+x^5Q$. Thus every row below identifies a binary matrix without requiring a dense matrix printout.

\begin{table}[htbp]\centering\footnotesize
\caption{Permutation-cover construction catalog. All integer distances are exact according to the corresponding certificates. C.g. is \emph{constituent} Tanner girth, not quantum Tanner girth. The supporting finite witnesses are recorded in the separate verification archive.}
\label{tab:Acatalog}
\begin{tabularx}{\textwidth}{@{}l X l c r c@{}}\toprule
Family & Defining data & $[[n,k,d_Q]]$ & Row wt. & C.g. & Role\\\midrule
Four-copy & $L=21$, $(0,1,5)$, $\mathcal P_4$ & $[[14112,338,30]]$ & 6 & 12 & P\\
Five-copy & $L=127$, $(0,3,55,111)$, $(P_j)$ & $[[806450,450,215]]$ & 8 & 10 & A\\
Five-copy & $L=255$, $(0,1,48,69)$, $(P_j)$ & $[[3251250,578,520]]$ & 8 & 10 & A\\
Five-copy & $L=255$, $(0,1,70,79)$, $(P_j)$ & $[[3251250,882,475]]$ & 8 & 10 & A\\
Eleven-copy & $L=255$, $(0,36,67,184,231)$, affine $(P_j)$ & $[[15736050,512,1232]]$ & 10 & 10 & A\\
Singer & $q=2$, $m=7$, affine rule & $[[43218,1352,14]]$ & 6 & 12 & A\\
Singer & $q=8$, $m=73$, affine rule & $[[4700178,9248,420]]$ & 6 & 12 & P\\
Singer & $q=32$, $m=1057$, affine rule & $[[985413618,111392,1725\le d_Q\le2114]]$ & 6 & 12 & E\\\bottomrule
\end{tabularx}
\end{table}
\FloatBarrier
The additional exact-preservation examples are especially useful when the goal is a computable distance rather than high rate. In contrast, the Singer entries retain additional kernel components; the large-$q$ interval is not presented as an exact distance.

\subsection{Fixed cyclic ideals and sparse check representations}\label{sec:fixed}
\subsubsection{From a cyclic code to its sparse parity-check representations}
As in the permutation-block construction of Section~\ref{sec:hplifts}, we first construct a sparse classical parity-check matrix $H$ and then apply the square hypergraph product~\eqref{eq:hgp}, rather than use the commuting-block quantum checks~\eqref{eq:bb} of Section~\ref{sec:ghp}. Here, however, we keep the classical cyclic code fixed and change its parity-check representation.

We return to the difficulty that motivated our investigation. Classical cyclic codes can offer attractive dimensions and distances, but an algebraic description of such a code does not automatically supply a low-weight parity-check matrix. A hypergraph product is sparse \emph{when its constituent checks are sparse}; it does not turn a dense constituent check into a sparse one. This suggests separating the choice of the classical cyclic code from the choice of its parity-check representation.

The length-$45$ example below makes the distinction tangible. Two different weight-five circulant checks define exactly the same $[45,6,18]$ cyclic code, yet their Tanner graphs have $945$ and $1080$ simple six-cycles. Both give the same $[[4050,72,18]]$ square hypergraph-product parameters. The code is fixed, but its sparse check graph is not. At length $63$ we will see a sharper distinction: one representation has $63$ four-cycles while another, with the same kernel, has none.

The fixed-ideal approach therefore asks a different question from the approaches in Sections~\ref{sec:ghp} and~\ref{sec:hplifts}. Instead of prescribing some root contributions while changing a commuting matrix, or lifting a constituent with permutation blocks, we fix the \emph{entire cyclic kernel} and seek alternative sparse parity-check polynomials for it. We can then compare their weights and Tanner graphs without changing the underlying classical code. This is a change of representation, not an automatic improvement of the quantum minimum distance.

Fix an odd length $L$ and a polynomial $g_0\mid x^L+1$.  We seek a short support $S\subset\Z_L$ such that
\begin{equation}\label{eq:TypeC}
 h_S(x)=\sum_{s\in S}x^s,\qquad
 \gcdp(h_S,x^L+1)=g_0.
\end{equation}
The word ``exact'' matters here.  A polynomial divisible by $g_0$ has all the requested roots, but may have others as well; those extra roots alter the kernel.  By~\eqref{eq:gcd}, requiring the exact gcd in~\eqref{eq:TypeC} ensures that each admissible check represents the same classical code, of dimension $\deg g_0$.  As a square HGP constituent, it gives
\begin{equation}\label{eq:Cpar}
 [[2L^2,\;2(\deg g_0)^2,\;d(\Ker H_{h_S})]],
\end{equation}
with quantum-check row weight $2|S|$.  We can therefore improve the \emph{check representation}---its row weight or Tanner graph---without altering the underlying classical kernel or these HGP parameters.  This does not imply that different check representations decode equally well; decoding behavior must be compared separately.

Before examining individual supports, we can reject some choices for elementary algebraic and combinatorial reasons.  If $x+1\nmid g_0$, then $|S|$ must be odd, since an even-weight polynomial would introduce the unwanted factor $x+1$.  Also, a weight-$w$ circulant has $w(w-1)$ directed differences.  For its Tanner graph to be free of four-cycles these differences must occupy distinct nonzero residues of $\Z_L$, so necessarily $w(w-1)\le L-1$.  These restrictions are inexpensive necessary tests, not existence theorems.  Their value is that they narrow the possible supports before we perform detailed calculations.

The parity and difference-count restrictions narrow the search, but they do not yet tell us whether different admissible supports will behave differently. The next examples hold the cyclic kernel fixed and compare the sparse parity-check matrices that represent it.

\begin{example}[One cyclic code, different Tanner graphs]
For the length-$45$ comparison announced above, choose
\[
 g_0=(x^2+x+1)(x^4+x+1),\qquad \deg g_0=6.
\]
Two weight-five supports satisfying~\eqref{eq:TypeC} are
\[
 S_1=\{0,1,3,12,17\},\qquad
 S_2=\{0,1,3,27,32\}.
\]
Both supports have distinct directed differences, so neither constituent Tanner graph contains four-cycles.  Both define the same $[45,6,18]$ cyclic code and hence the same $[[4050,72,18]]$ square HGP code parameters, with check-row weight ten.  Yet their constituent graphs have $945$ and $1080$ simple six-cycles, respectively.  Thus the common kernel fixes the algebraic code, while the choice of a check representation still determines important graph properties.
\end{example}

\begin{example}[An early rejection and a lighter check]
At $L=63$, prescribe
\[
 g_0=(x^2+x+1)(x^3+x^2+1)(x^6+x^5+1).
\]
This example begins with a support that is algebraically correct but graph-theoretically unsuitable.  Take $S_-=\{0,1,9,23,54\}$.  Its polynomial has \emph{exactly} the desired gcd, yet its Tanner graph contains $63$ four-cycles.  We can recognize the obstruction before constructing the full graph by examining the support differences modulo shorter divisors of $63$.  Let $C_m(a)$ count the ordered differences of $S_-$ equal to $a$ modulo $m$.  For the projections modulo $21$ and $9$,
\[
 C_{21}(9)=2,\qquad
 (C_9(0),C_9(3),C_9(6))=(6,0,0).
\]
The two differences counted at residue $9$ modulo $21$ would have to occupy distinct compatible classes modulo $9$, but only one such class is available.  The corresponding Hall test therefore fails:
\[
 2>\min\{6,1\}+\min\{0,1\}+\min\{0,1\}=1.
\]
In fact, these two projected difference counts force at least $63$ four-cycles, and $S_-$ attains that bound.

The same cyclic code admits a better support.  For $S_+=\{0,1,5,28,49\}$, the gcd is unchanged, but all directed differences are distinct.  Its constituent graph therefore has no four-cycles, and the square HGP still has parameters $[[7938,242,26]]$ and check-row weight ten.  Weight-seven checks with the same kernel also occur in the fixed-ideal classification, but their HGP row weight is fourteen.  What has improved here is the sparse parity-check representation of a fixed code, not its quantum minimum distance.
\end{example}

\paragraph{What the examples teach.}
The lesson is not simply that some supports have fewer cycles than others.  It is that we can hold the classical code fixed and still improve how it is checked.  The exact gcd certifies that the kernel has not changed; the support-difference test determines whether the new matrix avoids four-cycles.  For small supports, checking the differences directly is often enough.  When the period has useful divisors, projected difference counts and Hall-type conditions can reject whole families of supports before the full exponents are chosen.  Their proofs and more extensive classifications belong to a specialized treatment of fixed-ideal constructions.

\paragraph{Construction procedure for a prescribed cyclic ideal.}
The examples show why the algebraic and graph tests are complementary. An exact gcd preserves the constituent code, while the support differences govern its short Tanner cycles. A useful construction procedure is therefore to keep these tests separate and compare only the checks that pass both.
\begin{enumerate}[label=\textbf{\arabic*.}]
\item Choose $L$, the desired exact factor $g_0$, and a small target check weight $w$.  Apply the parity and difference-count restrictions above.
\item Construct or enumerate supports $S$ with $g_0\mid h_S$.  Then compute the \emph{exact} gcd in~\eqref{eq:TypeC}; discard checks with extra common factors.
\item Test the directed differences $(s-t)\bmod L$ for distinct $s,t\in S$.  If each nonzero difference occurs at most once, the constituent Tanner graph has no four-cycle.  When the test fails, retain the repeated-difference counts to measure the obstruction rather than merely reporting failure.
\item For a search based on shorter projections of $\Z_L$, screen the projected difference counts before trying all full exponents.  Capacity bounds, difference-shadow Hall tests, and compatibility equations can exclude some projected patterns.  They are \emph{necessary} tests: passing them does not guarantee that a four-cycle-free support exists.
\item Compare surviving supports of the same exact gcd by check weight and, when helpful, their six- and eight-cycle counts.  Verify the classical distance once for the common kernel.  Do not interpret a smaller cycle count as a demonstrated decoding gain without simulations.
\end{enumerate}

\subsubsection{A small catalog of checks for prescribed cyclic ideals}\label{sec:ccatalog}
The following table deliberately includes \emph{alternative check polynomials for the same cyclic ideal}. Let $p_S(x)=\sum_{s\in S}x^s$ as above. The support, length, and exact gcd completely specify the constituent circulant $H_{p_S}$; the square HGP is defined by~\eqref{eq:hgp}. Thus the paired rows at lengths 45, 63, 85 and 105 do not represent eight different classical codes. They demonstrate how a designer can alter the Tanner graph while holding the cyclic code and HGP parameters fixed.
\begin{table}[htbp]\centering\footnotesize
\caption{Representative fixed-ideal supports. $N_4$ is the \emph{constituent} four-cycle count. Every displayed code distance is exact for the stated cyclic kernel. The length-$105$ distance follows from its repeated $[7,3,4]$ simplex constituent; the length-$85$ pair belongs to the additional fixed-ideal search reported below.}
\label{tab:Ccatalog}
\begin{tabularx}{\textwidth}{@{}r X l r r c@{}}\toprule
$L$ & Support $S$ of $p_S$ & $[[n,k,d_Q]]$ & Row wt. & $N_4$ & Role\\\midrule
45 & $\{0,1,3,12,17\}$ & $[[4050,72,18]]$ & 10 & 0 & P\\
45 & $\{0,1,3,27,32\}$ & $[[4050,72,18]]$ & 10 & 0 & A\\
63 & $\{0,1,9,23,54\}$ & $[[7938,242,26]]$ & 10 & 63 & A\\
63 & $\{0,1,5,28,49\}$ & $[[7938,242,26]]$ & 10 & 0 & P\\
85 & $\{0,1,4,14,54\}$ & $[[14450,128,40]]$ & 10 & 0 & P\\
85 & $\{0,66,72,77,84\}$ & $[[14450,128,40]]$ & 10 & 0 & A\\
105 & $\{0,2,4,12,23\}$ & $[[22050,18,60]]$ & 10 & 105 & A\\
105 & $\{0,1,3,7,21\}$ & $[[22050,18,60]]$ & 10 & 0 & A\\\bottomrule
\end{tabularx}
\end{table}
\FloatBarrier
For $L=45$, the exact common gcd is $(x^2+x+1)(x^4+x+1)$; the six-cycle counts are $945$ and $1080$. For $L=63$ it is $(x^2+x+1)(x^3+x^2+1)(x^6+x^5+1)$, and the two supports are separated by the difference-shadow obstruction illustrated above. At $L=105$ both gcds are $x^3+x+1$: the 105-versus-zero four-cycle comparison remains valid even though the full cyclic kernel, dimension, and distance are identical. Consequently the table is a catalog of \emph{parity-check representations}, not a claimed list of eight inequivalent quantum codes. More complicated support projections may be deferred to a specialized fixed-ideal manuscript.
The length-$85$ pair also has the same exact gcd, with $850$ and
$1955$ simple six-cycles in its respective constituent Tanner graphs.

\subsubsection{A family of sparse checks across several cyclic ideals}
\label{subsec:Cfamily}
The preceding examples vary the sparse check while keeping the cyclic
code fixed. A complementary experiment changes the prescribed cyclic
ideal itself. This produces different classical constituent codes,
not just alternative parity-check matrices for one code. To make the
selection reproducible, we first choose a divisor $g_0$ of $x^L+1$,
then seek weight-four or weight-five polynomials satisfying
$g_0\mid h_S$. If $r_j=x^j\bmod g_0$, then a five-term
candidate $h_S=1+x^a+x^b+x^c+x^d$ can be found by requiring
\[
 r_d=1+r_a+r_b+r_c.
\]
For weight four, we analogously use $r_c=1+r_a+r_b$.
These are divisibility conditions only: we subsequently require
$\gcdp(h_S,x^L+1)=g_0$ exactly and test the directed differences
of $S$ to exclude four-cycles. We finally compute the distance of
the cyclic kernel, rather than inferring it from the roots or the
Tanner girth.

Table~\ref{tab:Cfamily} includes examples from the earlier length-$63$
weight-four and weight-five census and from targeted searches at
$L=85,91,93,105$. Each support specifies $h_S(x)=\sum_{s\in S}x^s$
and therefore fully determines the circulant and square HGP. All
listed distances are exact: the binary cyclic kernels were
reconstructed and their nonzero codewords exhaustively enumerated.
The constituent Tanner graphs have no four-cycles. These examples
show that favorable finite-length results recur under controlled
choices of roots and supports; they do not establish asymptotic
distance or decoding-performance guarantees, nor do they claim
new parameter records.

\begin{table}[htbp]\centering\footnotesize
\setlength{\tabcolsep}{4pt}
\caption{Additional, reconstructable fixed-ideal square-HGP codes from
 different prescribed cyclic ideals. Each row specifies $L$ and the
 support $S$ of $h_S(x)$. The distances are exact; $w_Q=2|S|$ is the
 quantum-check row weight. All constituent Tanner graphs have
 $N_4=0$. The first row reproduces the published C1 HGP code~\cite{PanteleevKalachev2021}. These are examples, not a best-known-code comparison.}
\label{tab:Cfamily}
\begin{tabularx}{\textwidth}{@{}r X l r@{}}\toprule
$L$ & $S$ & $[[n,k,d_Q]]$ & $w_Q$\\\midrule
63 & $\{0,3,34,41,57\}$ & $[[7938,578,16]]$ & 10\\
63 & $\{0,1,14,16,22\}$ & $[[7938,392,22]]$ & 10\\
63 & $\{0,3,17,37,56\}$ & $[[7938,288,24]]$ & 10\\
63 & $\{0,1,4,17,35\}$ & $[[7938,162,28]]$ & 10\\
63 & $\{0,1,3,7,48\}$ & $[[7938,72,32]]$ & 10\\
63 & $\{0,1,8,27\}$ & $[[7938,338,23]]$ & 8\\
63 & $\{0,1,20,60\}$ & $[[7938,200,27]]$ & 8\\
63 & $\{0,1,3,57\}$ & $[[7938,98,31]]$ & 8\\
\addlinespace[2pt]
85 & $\{0,6,19,36\}$ & $[[14450,162,37]]$ & 8\\
85 & $\{0,6,20,37,72\}$ & $[[14450,128,40]]$ & 10\\
91 & $\{0,24,30,37,55\}$ & $[[16562,288,36]]$ & 10\\
93 & $\{0,61,62,79\}$ & $[[17298,242,32]]$ & 8\\
93 & $\{0,11,33,73,90\}$ & $[[17298,98,46]]$ & 10\\
105 & $\{0,14,52,85\}$ & $[[22050,242,40]]$ & 8\\
105 & $\{0,16,42,43,90\}$ & $[[22050,98,52]]$ & 10\\\bottomrule
\end{tabularx}
\end{table}
\FloatBarrier

The recurrence is not confined to changes of $g_0$.
In exhaustive censuses of five-term supports containing exponent zero,
three prescribed cyclic ideals admit many four-cycle-free
representations with the \emph{same} exact kernel:
$4140$ supports at $L=85$ for the $[[14450,128,40]]$ code,
$10300$ at $L=93$ for $[[17298,98,46]]$, and
$16320$ at $L=105$ for $[[22050,98,52]]$.
The respective constituent Tanner graphs display
$14$, $30$, and $25$ different simple six-cycle counts.
These are counts of normalized supports, not of inequivalent quantum
codes; nonetheless, differing cycle counts distinguish Tanner graphs.
For example, the two $L=85$ supports in
Table~\ref{tab:Ccatalog} realize the minimum and maximum observed
six-cycle counts, $850$ and $1955$, within that fixed-ideal census.
This separates two useful choices in the fixed-ideal procedure: changing
the prescribed ideal changes the algebraic code, whereas changing its
sparse polynomial representation changes the parity-check graph while
preserving the code. The variety in both searches is evidence that
this is a repeatable finite-length design method, not an isolated
favorable example. Decoding comparisons remain a separate question.

\section{Design lessons and a reusable decision sequence}\label{sec:conclusion}
The three routes began as different answers to the same difficulty: cyclic factors offer strong algebraic control, but sparse checks and large quantum distance require additional choices. Within the root-controlled LP route itself, some examples start by prescribing simple constituent ranks and seeking very sparse representatives with favorable Tanner graphs; others start from the root structure of a known construction and vary the sparse entries to seek a certified distance improvement. These are complementary design objectives within one method. Prescribed roots and rank deficiencies control dimension, whereas the choice of polynomial representatives supplies the freedom to optimize check weight, cycle counts, and logical distance. The root-controlled LP method varies sparse polynomial entries in commuting blocks while prescribing constituent rank contributions. Permutation-block lifts change the connections in a classical HGP constituent while tracking its kernel. Fixed-ideal constructions retain an entire cyclic kernel and seek a better sparse parity-check representation.  A cover may preserve a kernel or enlarge it; a root-preserving substitution may introduce a short logical operator; and two checks for the same cyclic code may have different Tanner graphs.  These possibilities explain why the methods complement one another without being equivalent.

For a new design, we therefore begin by specifying the CSS architecture and the desired check weights and dimension.  The factorization of $x^N+1$, a gcd calculation, or a small finite-field rank calculation narrows the algebraic choices.  Support differences and permutation-block products then expose undesirable Tanner cycles, while a separate kernel calculation determines whether a cover added components that must be analyzed.  In the commuting-block constructions, the sparse-completion screen can reject particularly short logical relations before a full distance computation. When the logical root components admit smaller cyclic quotients, their nontrivial logical distances give an additional computable lower-bound screen; the length-$2550$ example shows both its value and its limitations.  Only after these inexpensive checks do we attempt to certify both CSS logical distances, or the constituent distances required by an HGP construction. Practical distance-certification tools, such as QEDist~\cite{Lee2026QEDist}, provide a complementary approach; no computation in the present examples is attributed to QEDist.  Finally, comparisons with the literature should match length and check density as closely as possible, and decoding claims require a specified decoder and noise model.  This is the intended contribution of the paper: not a universal guarantee of good codes, but reproducible algebraic steps that make the search for them more directed.

\bibliographystyle{unsrt}
\bibliography{references}

\begin{thebibliography}{10}

\bibitem{MacKayMitchisonMcFadden2004}
D.~J.~C. MacKay, G.~Mitchison, and P.~L. McFadden.
\newblock Sparse-graph codes for quantum error correction.
\newblock {\em IEEE Transactions on Information Theory}, 50(10):2315--2330,
  2004.

\bibitem{BravyiEtAl2024}
S.~Bravyi, A.~W. Cross, J.~M. Gambetta, D.~Maslov, P.~Rall, and T.~J. Yoder.
\newblock High-threshold and low-overhead fault-tolerant quantum memory.
\newblock {\em Nature}, 627:778--782, 2024.

\bibitem{PanteleevKalachev2021}
P.~Panteleev and G.~Kalachev.
\newblock Degenerate quantum {LDPC} codes with good finite length performance.
\newblock {\em Quantum}, 5:585, 2021.

\bibitem{PanteleevKalachev2022}
P.~Panteleev and G.~Kalachev.
\newblock Quantum {LDPC} codes with almost linear minimum distance.
\newblock {\em IEEE Transactions on Information Theory}, 68(1):213--229, 2022.

\bibitem{CalderbankShor1996}
A.~R. Calderbank and P.~W. Shor.
\newblock Good quantum error-correcting codes exist.
\newblock {\em Physical Review A}, 54:1098--1105, 1996.

\bibitem{Steane1996}
A.~M. Steane.
\newblock Multiple-particle interference and quantum error correction.
\newblock {\em Proceedings of the Royal Society of London A}, 452:2551--2577,
  1996.

\bibitem{TillichZemor2014}
J.-P. Tillich and G.~Z{\'e}mor.
\newblock Quantum {LDPC} codes with positive rate and minimum distance
  proportional to the square root of the blocklength.
\newblock {\em IEEE Transactions on Information Theory}, 60(2):1193--1202,
  2014.

\bibitem{WangLinPryadko2023}
R.~Wang, H.-K. Lin, and L.~P. Pryadko.
\newblock Abelian and non-abelian quantum two-block codes.
\newblock In {\em Proc. 12th International Symposium on Topics in Coding (ISTC)}, pp.~1--5, 2023.

\bibitem{LinPryadko2024}
H.-K. Lin and L.~P. Pryadko.
\newblock Quantum two-block group algebra codes.
\newblock {\em Physical Review A}, 109(2):022407, 2024.

\bibitem{CoxLittleOShea2015}
David~A. Cox, John Little, and Donal O'Shea.
\newblock {\em Ideals, Varieties, and Algorithms: An Introduction to
  Computational Algebraic Geometry and Commutative Algebra}.
\newblock Springer, 4th edition, 2015.

\bibitem{Lee2026QEDist}
Jong~Yeon Lee.
\newblock {QEDist}: Practical exact distance certification for stabilizer
  codes.
\newblock arXiv:2611.21709 [quant-ph], 2026.

\bibitem{MacKayDavey2001}
D.~J.~C. MacKay and M.~C. Davey.
\newblock Evaluation of Gallager codes for short block length and high rate applications.
\newblock In {\em Codes, Systems, and Graphical Models}, vol.~123 of {\em IMA Volumes in Mathematics and its Applications}, pp.~113--130. Springer, 2001.

\bibitem{SmarandacheVontobel2012}
R.~Smarandache and P.~O. Vontobel.
\newblock Quasi-cyclic {LDPC} codes: Influence of proto- and Tanner-graph structure on minimum Hamming distance upper bounds.
\newblock {\em IEEE Transactions on Information Theory}, 58(2):585--607, 2012.

\end{thebibliography}

\end{document}